\documentclass[aps,prl,reprint,superscriptaddress,amsmath,amssymb,floatfix,nofootinbib,nobalancelastpage,longbibliography]{revtex4-2}
\usepackage{graphicx}
\usepackage{bm}
\usepackage[colorlinks=true,allcolors=blue]{hyperref}

\newcommand{\Hc}{\mathcal{H}}
\newcommand{\Mpch}{\,h^{-1}\,\mathrm{Mpc}}
\newcommand{\rel}{{\rm rel}}

\begin{document}

\title{Evidence for a relativistic dipole in galaxy clustering on linear scales}
\author{Zhenjie Liu}
\email[Contact author: ]{zhenjie.liu@ipmu.jp}
\affiliation{Kavli Institute for the Physics and Mathematics of the Universe (WPI), The University of Tokyo Institutes for Advanced Study (UTIAS), The University of Tokyo, Chiba 277-8583, Japan}
\affiliation{Center for Data-Driven Discovery (CD3), Kavli IPMU (WPI), UTIAS, The University of Tokyo, Kashiwa, Chiba 277-8583, Japan}
\date{\today}

\begin{abstract}
Galaxy clustering encodes the motion of matter not only through redshift-space distortions but also through relativistic perturbations to galaxy fluxes. The latter generate a distinctive asymmetry in the cross-correlation of bright and faint galaxies. Using the first data release of the Dark Energy Spectroscopic Instrument, we report, to our knowledge, the first observational evidence for this relativistic dipole at comoving pair separations of $30$--$120\Mpch$. Over $0.10<z<0.30$, we measure an amplitude relative to the linear prediction of $A=1.01\pm0.24$ (statistical) $\pm0.07$ (systematic). The amplitude is $4.17\sigma_{\rm JK}$ using the jackknife statistical error and $3.95\sigma_{\rm perm}$ using the flux-label permutation scatter. Across ten pairs of flux-selected populations, the measured dipoles track the predicted variation with a slope of $1.20\pm0.24$, supporting Doppler magnification as the dominant origin of the observed asymmetry. Our measurement establishes an observational route to probing cosmic velocities through relativistic flux perturbations, opening new opportunities to test the dynamics of large-scale structure.
\end{abstract}

\maketitle

\textit{Introduction.---} Galaxy redshift surveys are an important observational tool for studying large-scale structure and testing theories of gravity. The even multipoles of galaxy clustering probe the matter distribution and, through redshift-space distortions, gradients of the peculiar velocity field~\cite{Kaiser87}. Relativistic effects can make the cross-correlation of two galaxy populations asymmetric under reversal of the pair orientation, generating a dipole~\cite{McDonald09,BHG14,BHG16}. Its relativistic contributions include gravitational redshift and velocity effects such as Doppler magnification and terms sensitive to the evolution of galaxy abundance. Wide-angle geometry and the evolution of galaxy bias also generate a Newtonian dipole~\cite{BHG14,Bonvin23}. The relativistic terms probe the velocity field and gravitational potential. These measurements extend the cosmological reach of galaxy surveys, from testing the weak equivalence principle for dark matter and measuring gravitational slip~\cite{BonvinFleury18,BonvinPogosian23,SobralBlanco21} to calibrating relativistic corrections in searches for local primordial non-Gaussianity~\cite{SobralBlanco24}.

Doppler magnification is expected to dominate the relativistic dipole in low-redshift, flux-selected samples~\cite{Bonvin23}. A galaxy's peculiar motion away from us adds a Doppler contribution to its observed redshift. At fixed observed redshift, less of its redshift comes from cosmic expansion, so it lies closer than a galaxy with no line-of-sight peculiar motion. At the same intrinsic luminosity, the closer galaxy appears brighter ~\cite{KaiserHudson15,Bacon14,Bonvin17}. As galaxies move toward a region of higher density, those on the side closer to us tend to appear brighter, while those on the far side tend to appear dimmer. These flux shifts move galaxies across the boundaries of the bright and faint samples at different rates on the two sides. The resulting dipole offers a flux-based test of the large-scale velocity field, complementing conventional redshift-space distortions~\cite{Bonvin17,Bonvin23}. Joint fits of odd and even multipoles could also constrain magnification and evolution biases~\cite{SobralBlanco24}.

Although linear-theory predictions for the relativistic dipole are well established~\cite{McDonald09,BHG14,BHG16}, detecting this signal on linear scales remains an observational challenge. The BOSS bright--faint dipole was consistent with zero for a symmetric line of sight~\cite{Gaztanaga17}. The asymmetry reported by Alam \textit{et al.}\ drew most of its sensitivity from separations near $10\Mpch$~\cite{Alam17}, where nonlinear halo potentials and velocities affect its interpretation~\cite{Breton19,Saga20,Lepori25}. Forecasts for the DESI Bright Galaxy Survey (BGS) yielded signal-to-noise ratios of 4.4 for the power-spectrum dipole~\cite{BeutlerDiDio20} and 7.4 for the correlation-function dipole with optimal weighting of six luminosity groups~\cite{BHG16}. In a BGS-like mock at $\bar z=0.25$, a 90\% bright--10\% faint split yielded $18.9\sigma$, dropping to $7.9\sigma$ when an additional flux limit was imposed~\cite{Bonvin23}. Here we report evidence for this signal in DESI Data Release~1 (DR1). Combining four bright--faint splits gives an amplitude consistent with linear theory at $4.2\sigma_{\rm JK}$ above zero. Ten distinct flux-group pairings also follow the predicted population dependence, supporting the interpretation as a coherent peculiar velocity signal dominated by Doppler magnification.

\textit{Linear prediction.---} For a bright sample $B$ and a faint sample $F$, we orient pairs from bright to faint and evaluate the dipole at separation $d$ and pair-midpoint redshift $z$. At fixed redshift and line of sight, the linear density and Kaiser terms are even under pair reversal. Correlating them with the relativistic line-of-sight velocity term generates a dipole~\cite{Yoo09,BonvinDurrer11,ChallinorLewis11}. Using the standard Euler equation to combine the potential gradient and peculiar acceleration, the leading relativistic prediction is~\cite{McDonald09,BHG14,Bonvin23}
\begin{equation}
\begin{aligned}
\xi_1^{\rel}(d,z)&=\Hc fD^2 I_1(d)C_{\rm rel},\\
C_{\rm rel}&=b_Fq_B-b_Bq_F+\frac{3f}{5}(q_B-q_F),
\end{aligned}
\label{eq:linear-dipole}
\end{equation}
where $b_L$ is the linear bias of population $L$, $q_L=(5s_L-2)/(\chi\Hc)-5s_L-\dot{\Hc}/\Hc^2+e_L$, and $s_L$ and $e_L$ describe its responses to flux perturbations and number-density evolution. Here $\Hc=aH$, $D$ is the growth factor normalized today, $f=d\ln D/d\ln a$, and $\chi$ is the midpoint comoving distance; we use $c=1$. The dot denotes a conformal-time derivative and $I_1(d)=(2\pi^2)^{-1}\int_0^\infty dk\,kP(k)j_1(kd)$, where $P(k)$ is the present-day linear matter power spectrum and $j_1$ is the spherical Bessel function of order one. Doppler magnification contributes $5s_L\kappa_v$ to the galaxy number-count contrast, where $\kappa_v=[(\chi\Hc)^{-1}-1]V_\parallel$ and $V_\parallel$ is the line-of-sight peculiar velocity, positive away from the observer~\cite{KaiserHudson15,Bacon14,Bonvin17}. The enhancement at low $\chi\Hc$ makes changes in flux selection particularly informative. The baseline cosmology is flat $\Lambda$CDM with $\Omega_m=0.3153$ and $h=0.6736$~\cite{PlanckVI,CAMB}.

The Newtonian template includes wide-angle geometry and galaxy bias evolution~\cite{BHG14}. We omit the $f'$ term from growth-rate evolution along the light cone~\cite{Gaztanaga17} because including it raises the fitted amplitude by only about $0.2\%$. We model the dipole as
\begin{equation}
\xi_1^{\rm model}=A\,T_1+N_1,
\label{eq:model}
\end{equation}
where $T_1$ contains all modeled relativistic terms and $N_1$ is the Newtonian wide-angle and evolution background. Both include corrections for the radial integral constraint (RIC), as described below. The case $A=1$ is the baseline prediction, and $A=0$ retains the Newtonian dipole.

\textit{Measurement.---} We use the DESI DR1 \texttt{BGS\_BRIGHT} clustering catalogs \texttt{v1.5pip}~\cite{DESIDR1,Ross25,DESILSS,Bianchi25}. The parent sample contains 3.89 million galaxies with positive extinction-corrected $r$-band flux at individual redshifts $0.02<z<0.45$ over approximately $7473\,\mathrm{deg}^2$. The extinction-corrected $r$-band magnitude limits are 19.54 and 19.50 for northern and southern photometry, respectively~\cite{Hahn23}. We define flux groups separately in three regions, with two photometric areas in the North Galactic Cap (NGC) and one in the South Galactic Cap (SGC). Within each region, we sort galaxies by observed redshift and divide them into successive redshift blocks of about 20\,000 galaxies each. In each block, we rank them by extinction-corrected apparent $r$-band magnitude and divide them into five groups, each with about 20\% of the block's total galaxy weight. We form four bright--faint splits by taking the brightest one, two, three, or four flux groups as the bright sample. In each split, all remaining groups form the faint sample, and we cross-correlate the two samples. We combine the dipole amplitudes from all four splits to obtain our baseline result as stated later.

We use the Landy--Szalay estimator~\cite{LandySzalay93,Bonvin23} to measure the bright--faint cross-correlation and take its first Legendre moment as the dipole. For pair counting, we weight each galaxy and random point by $w_i=W_i(1+\bar n_iP_0)^{-1/2}$, where $W_i$ is its DESI catalog weight, $\bar n_i$ is the catalog mean number density, and $P_0=7000\,h^{-3}\mathrm{Mpc}^3$~\cite{DESILSS}. With shared random catalogs, we count pairs in bins of separation $d$, midpoint redshift $z$, and $\mu$, the cosine of the angle between the bright-to-faint separation vector and the line of sight to the comoving pair midpoint. The angular projection uses 20 equal-width bins in $\mu$. The main fit uses four midpoint-redshift bins of width 0.05 over $0.10<z<0.30$ and 18 separation bins of width $5\Mpch$ over $30<d<120\Mpch$. The low redshifts enhance Doppler magnification, and the lower separation cut reduces sensitivity to nonlinear velocities. The wider individual-galaxy redshift selection retains pairs near the fitted boundaries.

We calibrate the linear galaxy bias $b_L$, magnification slope $s_L$, and number-density evolution bias $e_L$ from the DESI data. For each flux group and redshift bin, we fit $b_L$ to the autocorrelation monopole over $25<d<60\Mpch$, weighting each separation bin by its inverse jackknife variance. We define the magnification slope as $s(m)=\partial\log_{10}N(<m)/\partial m$, where $N(<m)$ is the cumulative weighted count of galaxies brighter than apparent $r$-band magnitude $m$ at fixed redshift. At the internal flux boundaries, we use centered differences with magnitude offsets of $\pm0.1\,\mathrm{mag}$. For a group bounded by $m_1<m_2$, we follow the two-boundary treatment of the faint sample in Ref.~\cite{Bonvin23} and use the effective slope $s_L=[p_2s(m_2)-p_1s(m_1)]/(p_2-p_1)$, where $p_i=N(<m_i)/N_{\rm tot}$ is the cumulative weighted fraction at $m_i$. By fitting the cumulative luminosity function $n(<M,z)=N_\ast\bigl(<M+Q(z-z_\ast)\bigr)\,10^{0.4P(z-z_\ast)}$~\cite{Lin99,Loveday15} to the DESI rest-frame $r$-band data, we obtain $Q=0.8$ and $P=-0.2$ for luminosity and number-density evolution, respectively. Here $M$ is the absolute magnitude and $N_\ast$ is the cumulative luminosity function at $z_\ast=0.225$. At fixed intrinsic luminosity boundaries~\cite{Maartens21}, using the measured $s_L$ to approximate the intrinsic luminosity-function slope gives $e_L=-(1+z)\ln(10)\left(Qs_L+0.4P\right)$. We average the template components over weighted random pairs in the same separation and midpoint-redshift bins as the data.

The RIC reduces the relativistic template normalization by about 10\%. Assigning random-point redshifts from the data absorbs radial fluctuations of the parent sample~\cite{deMattia19,Tamone20}. Ranking galaxies in redshift blocks makes the flux boundaries respond to relative fluctuations among the groups, absorbing part of their signal. We apply both subtractions to the theory through the survey window and the same dipole projection used for the data (Appendix~\ref{app:ric}).

We estimate the amplitude $A_k$ of each bright--faint split and the joint amplitude $A$ as
\begin{equation}
A_k=\frac{\sum_{z,d}W_k(\hat\xi_{1,k}-N_{1,k})}
              {\sum_{z,d}W_kT_{1,k}},
\qquad A=\sum_{k=1}^{4}c_kA_k,
\label{eq:Ak}
\end{equation}
where $\hat\xi_{1,k}$ is the measured dipole and $T_{1,k}$ and $N_{1,k}$ include their respective RIC corrections. The bin weight is $W_k=\xi_{1,k}^{\rel}/\sigma_k^2$, with $\xi_{1,k}^{\rel}$ the linear relativistic template before the RIC and $\sigma_k$ the bin's jackknife uncertainty. We derive the fixed minimum-variance coefficients from the flux-label permutation covariance $\mathsf C_{\rm perm}$ of the four split amplitudes as $\bm c=\mathsf C_{\rm perm}^{-1}\bm 1/ (\bm 1^{\rm T}\mathsf C_{\rm perm}^{-1}\bm 1)$. The coefficients are $\bm c=(0.612,0.245,0.089,0.054)$ for bright fractions of 20\%, 40\%, 60\%, and 80\%, respectively. We estimate the statistical uncertainty on $A$ using a jackknife over 100 angular regions. For generalized least-squares fits, we use the Hartlap factor to correct the inverse covariance~\cite{Hartlap07}.

\begin{figure*}[t]
\includegraphics[width=\textwidth]{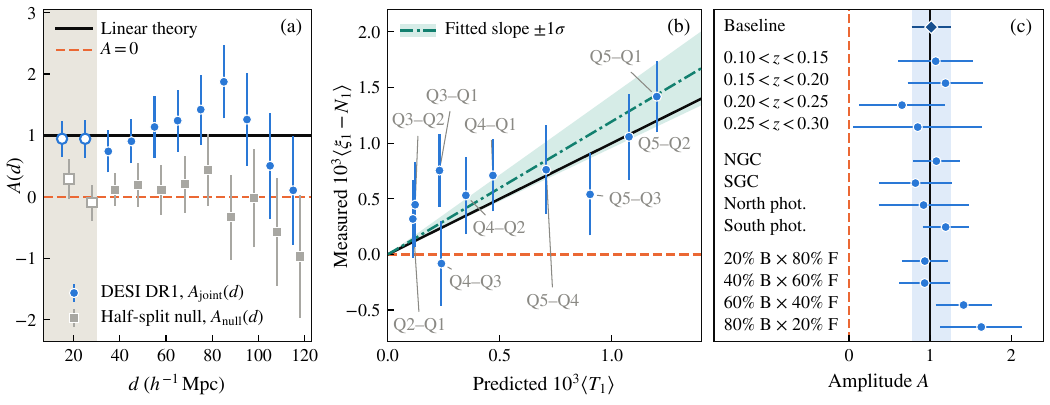}
\caption{\label{fig:results}Amplitude, population dependence, and consistency of the DESI DR1 dipole at $0.10<z<0.30$. Solid and dashed lines mark the linear prediction ($A=1$) and zero relativistic amplitude ($A=0$). (a) Joint amplitude of four bright--faint splits after Newtonian subtraction and normalization by the RIC-corrected relativistic template. The gray range (open symbols) is excluded from the baseline fit. Gray squares, offset by $3\Mpch$, show the half-split null $A_{\rm null}(d)$. (b) Newtonian-subtracted dipoles of the ten flux-group pairs against their RIC-corrected predictions. Q1 is faintest and Q5 brightest. The dash-dotted line and band show the slope fitted with the joint covariance and its $1\sigma$ uncertainty. (c) Amplitudes for the baseline sample (diamond and $1\sigma$ band), redshift bins, Galactic caps, photometric systems, and bright--faint splits.}
\end{figure*}

\textit{Evidence for the dipole.---} The joint dipole amplitude is consistent with the linear prediction $A=1$. We obtain
\begin{equation}
A=1.01\pm0.24\,(\mathrm{stat})\pm0.07\,(\mathrm{sys}).
\label{eq:result}
\end{equation}
The measured amplitude lies $4.17\sigma_{\rm JK}$ above zero. The systematic term summarizes the calibration and relative-redshift tests described below.

Figure~\ref{fig:results}(a) shows the joint amplitude in $10\Mpch$ separation bins. All nine bins in the fitted range have positive central values and are jointly consistent with the linear prediction ($\chi^2/\mathrm{dof}=0.38$ for $A=1$). The two bins below $30\Mpch$ also agree with $A=1$ within their jackknife uncertainties. Including them gives $A=0.99\pm0.18$ over $10<d<120\Mpch$. The baseline analysis excludes these bins to limit sensitivity to nonlinear effects, which can produce a turnover in the dipole near $20\Mpch$ in simulations~\cite{Saga20,Bonvin23,DamBonvin26}.

The gray squares in Fig.~\ref{fig:results}(a) show a null test. We split each of the five flux groups at random into two halves of equal expected weight and measure their cross-correlation dipole. The two halves sample the same population, so the predicted dipole vanishes. The nine separation bins in the fitted range agree with zero ($\chi^2/\mathrm{dof}=0.34$). Over the same range, the combined null amplitude is $A_{\rm null}=0.09\pm0.24$, which is normalized by the amplitude of the RIC-corrected template for the 20\% bright--80\% faint split.

We also test the signal by permuting the flux labels within each ranking region and redshift block (Appendix~\ref{app:permutation}). Within each redshift block, shuffling breaks the original link between flux labels and clustering while keeping the galaxy count in each flux group fixed. The resulting null distribution is approximately Gaussian, with mean $0.077$ and standard deviation $\sigma_{\rm perm}=0.257$, giving $A/\sigma_{\rm perm}=3.95$. Only three of 20\,000 permutations yield amplitudes at least as large as observed, giving a one-sided tail probability $p_{\rm perm}\simeq2.0\times10^{-4}$. While the permutations hold the observed large-scale structure fixed and thus do not sample variance across different cosmic realizations, the spatial jackknife captures part of the cosmic variance within the survey volume.

\begin{table}[!t]
\caption{\label{tab:terms}Weighted contributions relative to the linear relativistic dipole before the RIC. Within each split, we normalize each weighted component by the weighted relativistic dipole, then combine the four ratios with the baseline coefficients [Eq.~\eqref{eq:Ak}].}
\begin{ruledtabular}
\begin{tabular}{@{}lr@{}}
Physical contribution & Fraction\\
\hline
\multicolumn{2}{l}{\textbf{Relativistic terms}}\\
Density--local relativistic velocity coupling & $+13.6\%$\\
Density--Doppler magnification coupling & $+68.4\%$\\
Kaiser--Doppler magnification coupling & $+25.9\%$\\
Density--evolution bias coupling & $-5.8\%$\\
Kaiser--evolution bias coupling & $-2.1\%$\\
\hline
\multicolumn{2}{l}{\textbf{Newtonian terms}}\\
Wide-angle effect & $-6.2\%$\\
Bias evolution & $-2.6\%$\\
\end{tabular}
\end{ruledtabular}
\end{table}

\textit{Physical origin of the dipole.---} Doppler magnification is the largest contribution to the weighted relativistic prediction before the RIC (Table~\ref{tab:terms}). Its couplings to density and the Kaiser term contribute $68.4\%$ and $25.9\%$, respectively, or about $94\%$ in total. The local relativistic velocity term contributes $13.6\%$, and the two evolution-bias terms sum to $-7.9\%$. The explicit gravitational-redshift contribution, evaluated before applying the Euler equation, is about $1\%$ of the relativistic template. On the same normalization, the wide-angle and galaxy bias evolution terms sum to $-8.8\%$. Omitting Newtonian subtraction shifts the measured amplitude to $A=0.93$.

If Doppler magnification dominates, differences in how flux-selected populations respond to velocity-induced brightness changes should lead to a predictable variation in their cross-correlation dipoles. Figure~\ref{fig:results}(b) compares the measured dipoles for the ten pairs formed from the five flux groups with their linear predictions. For each pair, we subtract its Newtonian background and use the same compression weights for the measurement and the prediction. The predictions span about an order of magnitude. Pairs involving the brightest group have the largest predicted dipoles, mainly because its magnification slope is much steeper than those of its fainter partners. The four fainter groups have similar linear biases, and the brightest group's higher bias also provides a small boost to the predicted dipole. The measured dipoles follow this variation. A fit through the origin gives
\begin{equation}
A_{\rm pop}=1.20\pm0.24,
\label{eq:population}
\end{equation}
consistent with the predicted unit slope. Omitting all pairs involving each of the four fainter groups in turn gives slopes between 1.07 and 1.25. Removing the brightest group leaves smaller predicted signals and a less precise slope, $1.52\pm0.66$. The agreement across flux-group pairs, together with the template decomposition in Table~\ref{tab:terms}, supports Doppler magnification as the dominant contribution to the observed dipole.

\textit{Consistency across subsamples.---} Figure~\ref{fig:results}(c) compares the dipole amplitudes across redshift bins, Galactic caps, photometric systems, and bright--faint splits. The amplitude shows no clear redshift trend, with larger error bars at higher redshift partly because the Doppler magnification factor $(\chi\Hc)^{-1}-1$ decreases. We analyze the two Galactic caps separately to test sensitivity to differences in observing conditions and survey completeness. We also analyze the two photometric systems separately because their magnitude limits and calibrations differ. The amplitudes agree across the four measurements, with no clear evidence that the signal is driven by a particular sky region or photometric system. We also test the sensitivity of $A$ to the flux cut defining the bright and faint samples. The four nested splits are consistent with a common amplitude ($\chi^2/\mathrm{dof}=0.92$) when their correlations are included. The measured amplitudes are statistically consistent across these subsamples.

\textit{Systematic uncertainty.---} We estimate a systematic uncertainty of $0.07$ on the joint amplitude $A$ by combining the effects of relative redshift offsets between the bright and faint samples, magnification-slope calibration, and evolution-bias calibration.

Relative redshift offsets shift the line-of-sight separations of bright--faint pairs and mix the even multipoles into the dipole. We compare DESI and GAMA DR4 redshifts~\cite{Driver22,Baldry14} for about 73\,000 matched galaxies and express their differences as line-of-sight velocity offsets. We reweight the matches in $g-r$ color and fiber magnitude to better represent the DESI sample, then estimate a mean offset for each flux group in each redshift bin. A relative velocity offset $\Delta v$ (faint minus bright) shifts the radial pair separation by $\delta\chi=\Delta v/\Hc$, inducing a dipole $\delta\xi_1=-\delta\chi[\xi_0'+(2/5)\xi_2'+6\xi_2/(5d)]$, where $\xi_0$ and $\xi_2$ are the monopole and quadrupole of the cross-correlation, and primes denote derivatives with respect to $d$. Applying Eq.~\eqref{eq:Ak} to the induced dipoles gives $\Delta A=-0.010\pm0.005$, and we use $0.010$ in the systematic error budget. This estimate relies on a common GAMA redshift zero point across flux groups and on the matched galaxies being representative of the full DESI sample.

We test the magnification-slope calibration in nine variants by changing the finite-difference step at the internal flux boundaries, the fit interval near the survey flux limit, or the region used for calibration. Narrowing the fit interval at the survey flux limit gives the largest shift, $\Delta A=+0.030$. For evolution bias, we refit the luminosity function in different sky regions and redshift ranges. The largest shift, $\Delta A=-0.059$, comes from applying the South Galactic Cap calibration to the full sample. Combining the three contributions gives $\sqrt{0.010^2+0.030^2+0.059^2}\simeq0.07$, the systematic uncertainty quoted in Eq.~\eqref{eq:result}.

\textit{Conclusions.---} Using DESI DR1, we have obtained, to our knowledge, the first observational evidence for a relativistic dipole in the bright--faint galaxy cross-correlation at comoving pair separations of $30$--$120\Mpch$. Both its amplitude and its dependence on galaxy flux selection agree with the relativistic prediction, supporting Doppler magnification as the dominant origin of the observed asymmetry. These results demonstrate that relativistic perturbations to galaxy fluxes, long predicted to leave an imprint on large-scale structure, can now be accessed through galaxy clustering measurements.

The significance of this measurement extends beyond the detection of a relativistic effect. Conventional redshift-space distortions primarily probe velocity gradients. Through Doppler magnification, the relativistic dipole offers a complementary probe of coherent line-of-sight peculiar velocities on cosmological scales, without requiring separate distance or velocity measurements for individual galaxies. The combination of these two velocity responses within the same galaxy survey offers a route to testing the dynamical consistency of large-scale structure~\cite{BonvinOliveiraFrancoFleury20}. With larger survey volumes, improved nonlinear modeling, and better separation of relativistic contributions, the dipole could provide an independent test of how gravitational potentials drive the motion of matter~\cite{BonvinFleury18}. Our measurement establishes an observational foundation for this program.

\begin{acknowledgments}
\textit{Acknowledgments.---} We thank Masahiro Takada and Jingjing Shi for useful suggestions on this work. This work was supported by World Premier International Research Center Initiative (WPI), MEXT, Japan. We thank the Kavli Institute for the Physics and Mathematics of the Universe at the University of Tokyo for providing computing resources on its \texttt{iDark} cluster. 

This research used data obtained with the Dark Energy Spectroscopic Instrument (DESI). DESI construction and operations is managed by the Lawrence Berkeley National Laboratory. This material is based upon work supported by the U.S. Department of Energy, Office of Science, Office of High-Energy Physics, under Contract No. DE--AC02--05CH11231, and by the National Energy Research Scientific Computing Center, a DOE Office of Science User Facility under the same contract. Additional support for DESI was provided by the U.S. National Science Foundation (NSF), Division of Astronomical Sciences under Contract No. AST-0950945 to the NSF's National Optical-Infrared Astronomy Research Laboratory; the Science and Technology Facilities Council of the United Kingdom; the Gordon and Betty Moore Foundation; the Heising-Simons Foundation; the French Alternative Energies and Atomic Energy Commission (CEA); the National Council of Humanities, Science and Technology of Mexico (CONAHCYT); the Ministry of Science and Innovation of Spain (MICINN), and by the DESI Member Institutions: \href{https://www.desi.lbl.gov/collaborating-institutions/}{\nolinkurl{www.desi.lbl.gov/collaborating-institutions}}. The DESI collaboration is honored to be permitted to conduct scientific research on I'oligam Du'ag (Kitt Peak), a mountain with particular significance to the Tohono O'odham Nation. Any opinions, findings, and conclusions or recommendations expressed in this material are those of the author(s) and do not necessarily reflect the views of the U.S. National Science Foundation, the U.S. Department of Energy, or any of the listed funding agencies.

The data analysis code and figures were developed with assistance from Claude Opus 5.5 (Anthropic). At the author's direction, GPT-6.1 Sol (OpenAI) was used to cross-check the results reported in the manuscript. The author is responsible for the final manuscript and its scientific content.
\end{acknowledgments}

\textit{Data availability.---} We use the publicly available \href{https://data.desi.lbl.gov/public/dr1/survey/catalogs/dr1/LSS/iron/LSScats/v1.5pip/}{DESI DR1 clustering and random catalogs}~\cite{DESIDR1,DESILSS} and \href{https://www.gama-survey.org/dr4/data/cat/SpecCat/v27/SpecObjv27.fits}{GAMA DR4 spectroscopic redshifts}~\cite{Driver22}. The analysis code and the numerical results reported in this work will be made publicly available upon publication.

% All references cited by the Supplemental Material are included in this bibliography.
\nocite{PhipsonSmyth10}
\bibliography{refs}

\onecolumngrid
\vspace*{-8pt}
\section*{End Matter}
\vspace{-8pt}
\twocolumngrid
\appendix
\setcounter{secnumdepth}{1}

\section{Radial integral constraint}
\label{app:ric}

Two choices in the measurement absorb part of the dipole signal. Drawing random redshifts from observed galaxies transfers the parent sample's radial number-count fluctuations to the random catalog, so the pair-count estimator subtracts part of those fluctuations~\cite{deMattia19,Tamone20}. Ranking galaxies by flux in each redshift block keeps the weighted group fractions nearly fixed, so the flux boundaries move in response to Doppler magnification and absorb part of its effect on group counts. We compute the random-redshift term separately for the two photometric systems and the flux-ranking term separately for the three regions defined in Measurement.

For flux group $L$, we model the contrast entering the estimator as $\widehat\Delta_L=\Delta_L-\mathcal M_L$, where $\mathcal M_L=\Pi_{\mathrm{rand}}\Delta_{\rm tot} +\Pi_{\mathrm{flux}}(\Delta_L-\Delta_{\rm tot})$ is the removed mean. Here $\Delta_{\rm tot}$ is the parent-sample contrast. The operators $\Pi_{\mathrm{rand}}$ and $\Pi_{\mathrm{flux}}$ describe random redshift assignment and flux ranking, respectively. Expanding the correlation of $\widehat\Delta_B$ and $\widehat\Delta_F$ and subtracting the uncorrected result gives
\begin{equation}
\delta\xi_1^{\rm RIC}(d,z)
=\bigl[\langle\mathcal M_B\mathcal M_F\rangle
-\langle\Delta_B\mathcal M_F\rangle
-\langle\mathcal M_B\Delta_F\rangle\bigr]_{\ell=1}.
\label{eq:ric_dipole_change}
\end{equation}
Here $[\cdot]_{\ell=1}$ denotes the dipole projection.

Both operators use radial shell averages. Each shell has a comoving width of $10\Mpch$. The shell average of component $X$ over random points $R_j$ in shell $j$ of the relevant region is $\bar\Delta_{L,X}(j)=(\sum_{r\in R_j}W_r\Delta_{L,X}(\bm x_r))/S_j$, where $W_r$ is the catalog weight and $S_j=\sum_{r\in R_j}W_r$. The components are density, Kaiser distortion, and the line-of-sight velocity term. For fixed $L$ and $X$, we write $\Delta=\Delta_{L,X}$ and $\bar\Delta=\bar\Delta_{L,X}$ in the interpolations below.

For $\Pi_{\mathrm{flux}}$, we use the redshift blocks and shell averages of the flux-ranking region containing the position $\bm x$. Each redshift block contains about 20\,000 galaxies. Let $D_{\nu,j}$ contain the galaxies in redshift block $\nu$ and shell $j$. The fraction of the block's total catalog weight in that shell is $\omega_{\nu j}=(\sum_{a\in D_{\nu,j}} W_a)/ (\sum_{j'}\sum_{a\in D_{\nu,j'}} W_a)$. For a position at redshift $z$ between adjacent weighted block centers $\bar z_\nu$ and $\bar z_{\nu+1}$, we set $t_z=(z-\bar z_\nu)/(\bar z_{\nu+1}-\bar z_\nu)$ and interpolate the shell weights,
\begin{equation}
(\Pi_{\mathrm{flux}}\Delta)(\bm x)
=\sum_j [(1-t_z)\omega_{\nu j}+t_z\omega_{\nu+1,j}]\,\bar\Delta(j).
\label{eq:ric_ranking_average}
\end{equation}

For $\Pi_{\mathrm{rand}}$, we use the shell averages of the photometric system containing $\bm x$. At comoving distance $\chi=|\bm x|$ between adjacent shell centers, we use $t_\chi=(\chi-\chi_j)/(\chi_{j+1}-\chi_j)$ to interpolate,
\begin{equation}
(\Pi_{\mathrm{rand}}\Delta)(\bm x)
=(1-t_\chi)\bar\Delta(j)+t_\chi\bar\Delta(j+1).
\label{eq:ric_random_average}
\end{equation}

We compute the point--shell and shell--shell correlations in Eq.~\eqref{eq:ric_dipole_change} from the linear power spectrum, using the random pairs and the same pair weights and angular projection as in the measurement. We evaluate $b_L$ and $q_L$ at the centers of the pair-midpoint distance bins and combine the corrections into the fitted redshift bins with weighted $RR$ counts. Setting all $q_L$ to zero gives the Newtonian correction. Subtracting it from the full result gives the relativistic correction. We add these signed corrections to $N_1$ and $T_1$, respectively, in Eq.~\eqref{eq:model}. In our work, the RIC suppresses the relativistic template more strongly at larger pair separations and lower redshifts.

\section{Label permutations and covariance estimation}
\label{app:permutation}

We shuffle the five flux-group labels within each redshift block of each flux-ranking region, keeping the galaxy positions, weights, and group counts in each block fixed. The permutations therefore preserve the parent sample's clustering and each group's approximate redshift distribution while disrupting the association between flux labels and galaxy positions. The fixed pair geometry lets us precompute each galaxy's contribution to the dipole. For each permutation, we sum and renormalize these contributions with the new labels, avoiding repeated pair counts.

For fixed separation and midpoint-redshift bins, an ordered pair $a\to b$ in Galactic cap $s$ and angular bin $i$ has kernel
\begin{equation}
G_{ab}=\frac{3\Delta\mu\,\mu_i}{2(1-\Delta\mu^2/4)}
\frac{S_{R_{0,s}}^2-\sum_{r\in R_{0,s}}w_r^2}
{\sum_{s'}RR_{s'}(z,d,\mu_i)}.
\label{eq:permutation_kernel}
\end{equation}
Here $\mu_i$ and $\Delta\mu$ are the angular bin center and width. The first factor implements the discrete dipole projection. For a unit dipole, summing over the centers of equal-width bins gives $(3/2)\Delta\mu\sum_i\mu_i^2=1-\Delta\mu^2/4$, so dividing by this factor restores unit response. We apply the same correction in the dipole estimator used for the data. The second factor combines the Landy--Szalay random-pair normalization with the weights for combining the caps. We write $S_X=\sum_{x\in X}w_x$ for the total weight of a set, denote the random--random catalog by $R_{0,s}$, and use $RR_{s'}$ for the weighted ordered random-pair count in cap $s'$. We set $G_{ab}=0$ outside the selected bins or when the denominator vanishes. Reversing a pair flips $\mu_i$ and leaves its normalization fixed, so $G_{ab}=-G_{ba}$.

In each split, set $l_a=1$ for bright galaxies in $B$ and $l_a=0$ for faint galaxies in $F$. For each galaxy, we precompute $V_a=\sum_{b\in D}w_bG_{ab}$ and $U_a=\sum_{r\in R}w_rG_{ar}$, where $D$ is the galaxy data catalog and $R$ denotes the randoms used for data--random counts. The projected data--data numerator is $\sum_{a,b\in D}l_a(1-l_b)w_aw_bG_{ab}$. In the expansion of this sum, antisymmetry cancels the bright--bright sum $\sum_{a,b\in D}l_al_bw_aw_bG_{ab}$, leaving $\sum_a l_aw_aV_a$. The random--random dipole also vanishes. The bright--faint, bright--random, and random--faint contributions in cap $s$ then give
\begin{equation}
\begin{aligned}
\hat\xi_{1,s}(d,z)={}&\frac{\sum_a l_aw_aV_a}{S_BS_F}\\
&-\frac{\sum_a l_aw_aU_a}{S_BS_R}
+\frac{\sum_a(1-l_a)w_aU_a}{S_FS_R}.
\end{aligned}
\label{eq:linear}
\end{equation}
We recompute $S_B$ and $S_F$ after each permutation and sum the two cap contributions, $\hat\xi_1=\sum_s\hat\xi_{1,s}$.

We estimate $\mathsf C_{\rm perm}$ as the sample covariance of 20\,000 vectors of four split amplitudes estimated with Eq.~\eqref{eq:Ak} and the template without the RIC correction. This covariance determines the combination coefficients $c_k$. For comparison with the observed amplitude, we renormalize the permuted amplitudes with the RIC-corrected template, combine the splits using the fixed $c_k$, and subtract the same Newtonian background as for the data.

\end{document}